\documentclass[aps,pra,reprint,groupedaddress,amsmath,amssymb,floatfix]{revtex4-2}
\usepackage{graphicx}
\usepackage{bm}
\usepackage[hidelinks]{hyperref}
\hypersetup{pdftitle={Entangling two qubits with unequal couplings to a common cavity},
pdfauthor={Zheng-Hao Guo, Yi-Fan Ye, and Zi-Min Li}}
\graphicspath{{figures/}}
\newcommand{\ket}[1]{|#1\rangle}
\newcommand{\bra}[1]{\langle#1|}
\newcommand{\Tr}{\operatorname{Tr}}
\newcommand{\D}{\mathcal D}
\begin{document}
\title{Entangling two qubits with unequal couplings to a common cavity}
\author{Zheng-Hao Guo}
\author{Yi-Fan Ye}
\author{Zi-Min Li}
\email{zimin.li@csu.edu.cn}
\affiliation{Institute of Quantum Physics, Hunan Key Laboratory of Nanophotonics and Devices,
Hunan Key Laboratory of Super-Microstructure and Ultrafast Process, School of Physics,
Central South University, Changsha 410083, China}
\date{December 3, 2026}

\begin{abstract}
When two qubits with equal bare frequencies couple unequally to a common cavity, different dispersive shifts break exchange resonance and limit entanglement generation.
We develop a detuning-compensation scheme for Bell-state preparation and half-exchange entangling gates with fixed, unequal couplings.
In the effective dispersive model, we derive the bare frequency offset that restores resonance and the surrounding window permitting equal excitation sharing.
Choosing the stopping time at each frequency in this window implements the same effective half-exchange gate up to local phase rotations.
In the full qubit-cavity dynamics, we separate incomplete vacuum return from mismatch in the qubit amplitudes and phases and show that compensation suppresses this mismatch.
A longer gate near a window edge improves vacuum return, yet added decoherence can outweigh this gain.
As a concrete benchmark, we apply the analytic offset as a smooth-pulse plateau to two tunable transmons with strongly unequal couplings.
Once the duration is calibrated from single-excitation populations, a multilevel-enhanced conditional phase remains the dominant lossless error.
Under weak cavity and qubit loss, compensation raises the three-level average logical gate fidelity from 0.9523 at equal bare frequencies to 0.9967.
These results provide an analytically guided calibration route toward high-fidelity entangling gates in superconducting and hybrid platforms with fixed, asymmetric bus couplings.
\end{abstract}
\maketitle

\section{Introduction}
A common cavity allows two qubits to exchange an excitation even when their direct interaction is negligible~\cite{Zheng2000}. The two couplings to the cavity can differ because each depends on the transition dipole and the local cavity field. In one hybrid device, for example, a transmon and a semiconductor charge qubit were coupled to the same resonator with strengths \(g/(2\pi)\) of about 128 and 36~MHz, respectively~\cite{Scarlino2019}. In a superconducting circuit, the coupling capacitances are fixed by the device geometry, whereas the transition frequencies of flux-tunable qubits can be adjusted in situ. Frequency tuning has been used to bring two qubits into mutual resonance for a chosen interaction time while both remain detuned from the cavity~\cite{Majer2007}.

With the couplings fixed, coherent exchange can entangle the qubits. If one qubit is initially excited, the pair reaches a Bell state when the excitation is shared equally and the cavity returns to vacuum. This mechanism differs from preparing a Bell-like state by varying the collective qubit--oscillator coupling to follow a dressed eigenstate~\cite{Gao2026Bell}. Virtual photon exchange has been used to entangle Rydberg atoms~\cite{Osnaghi2001} and proposed as a means of entangling distant spins~\cite{Warren2019}. Exchange oscillations have also been observed between spins in separate quantum dots~\cite{Dijkema2025}. Unequal couplings, however, complicate this Bell-state preparation. A virtual photon emitted by one qubit can be absorbed by the other, transferring the excitation, or reabsorbed by the emitting qubit itself, shifting its frequency. At equal bare frequencies, these unequal shifts leave a frequency mismatch between the qubits. Moving both qubits farther from the cavity reduces the differential shift and the exchange rate in the same proportion to leading order. The mismatch thus remains just as large relative to the exchange rate, and the receiving qubit can still fall short of half the excitation.

At equal bare frequencies, Dey found that the weaker coupling must be at least \(\sqrt{2}-1\) times the stronger one for equal sharing to occur~\cite{Dey2025}. A difference between the bare qubit frequencies can offset the unequal shifts induced by the cavity and restore resonance. Wei \textit{et al.} showed that matching the dressed frequencies restores nearly complete transfer between nonidentical emitters~\cite{Wei2025}, and numerical scans have located detunings that improve transfer for fixed unequal couplings~\cite{Yuvarajan2026}. Bell preparation, however, requires transferring only half of the excitation. Even when a residual mismatch reduces the maximum transfer, the exchange oscillation can still reach the halfway point on either side of resonance. What range of bare frequency differences permits equal sharing, and when should the exchange be stopped at each frequency?

We answer these questions within an effective dispersive model, obtaining the bare frequency offset that restores resonance, the surrounding window for equal sharing, and the required stopping time at each frequency. Because both the transfer speed and the window width are set by the exchange rate, reducing the weaker coupling makes the preparation slower and the allowed frequency window narrower. Moreover, adjusting the stopping time at each frequency in this window yields the same half-exchange entangling gate up to local phase rotations.

Preparing a Bell state tests one input, whereas the gate must produce the correct amplitudes and relative phases for any two-qubit input. To evaluate this four-state gate in the full qubit-cavity dynamics, we separate incomplete return to the cavity vacuum from mismatch in the qubit amplitudes and phases. This distinction clarifies when waiting for a cleaner cavity return is worth the extra exposure to loss. We then apply the predicted compensation frequency as the plateau of a smooth pulse for two tunable transmons. Calibrating the duration from simulated single-excitation populations allows us to identify which gate errors remain unresolved by population measurements alone.

\section{Model and Dispersive Exchange}

Figure~\ref{fig:reach}(a) shows two qubits with transition frequencies \(\epsilon_i\) (\(i=1,2\)) coupled to a common cavity mode of frequency \(\omega_c\).
With \(\hbar=1\) the rotating-wave Hamiltonian is
\begin{equation}
H=\omega_c a^\dagger a+\sum_{i=1}^2\epsilon_i\sigma_i^+\sigma_i^-
+\sum_{i=1}^2g_i(a^\dagger\sigma_i^-+a\sigma_i^+).
\label{eq:H}
\end{equation}
The real positive couplings are denoted by \(g_i\), and \(\delta_i=\epsilon_i-\omega_c\) are the qubit-cavity detunings.
Each interaction term transfers one excitation between a qubit and the cavity.
The total excitation number \(N=a^{\dagger}a+\sum_{i}n_{i}\) with \(n_{i}=\sigma_{i}^{+}\sigma_{i}^{-}\) is conserved.
For Bell preparation, one qubit is initially excited and the cavity is in vacuum.
The evolution therefore stays in the \(N=1\) sector.
The gate calculation also includes \(N=0\) and \(N=2\).

In the frame rotating at the cavity frequency, the Hamiltonian is \(H_{\mathrm{rot}}=H-\omega_{c}N\).
We write the bare states as \(|q_{1}q_{2},n_{c}\rangle\), with the cavity photon number last.
For one excitation the ordered basis is \(\{|10,0_{c}\rangle,|00,1_{c}\rangle,|01,0_{c}\rangle\}\).
Writing \(H_{\mathrm{rot}}\) in this basis gives the exact block
\begin{equation}
H_1=\begin{pmatrix}\delta_1&g_1&0\\g_1&0&g_2\\0&g_2&\delta_2\end{pmatrix}.
\label{eq:H1}
\end{equation}

The one-photon state mediates exchange between the two qubit excitations.
When \(|g_{i}/\delta_{i}|\ll 1\) for both qubits, the one-photon state is far off resonance and only weakly populated.
Virtual transitions through it still contribute to the qubit Hamiltonian.
A Schrieffer-Wolff transformation with generator \(S\) removes the qubit-cavity matrix elements to first order in \(g_{i}/\delta_{i}\) before projection onto the cavity vacuum~\cite{Bravyi2011}.
The second-order correction to the bare qubit Hamiltonian is
\begin{equation}
 \delta H_{\rm vac}^{(2)}=
 \sum_{i,j}\frac{g_i g_j}{2}
 \left(\frac{1}{\delta_i}+\frac{1}{\delta_j}\right)\sigma_i^+\sigma_j^- .
 \label{eq:vac-comm}
\end{equation}
In the term indexed by \(i,j\), qubit \(j\) emits a photon and qubit \(i\) absorbs it.
The two inverse detunings enter with equal weight (Appendix~\ref{app:dispersive}).
For \(i=j\) the photon returns to its emitter and shifts its frequency to \(h_{i}\).
For \(i\ne j\) the excitation moves to the other qubit with exchange matrix element \(J\)~\cite{Blais2007}.
Equation~\eqref{eq:vac-comm} gives
\begin{equation}
 h_i=\delta_i+\frac{g_i^2}{\delta_i},\qquad
 J=\frac{g_1g_2}{2}\left(\frac{1}{\delta_1}+\frac{1}{\delta_2}\right).
 \label{eq:shifts-exchange}
\end{equation}
The resulting four-state Hamiltonian in the vacuum block of the transformed basis is
\begin{equation}
 H_{\rm vac}^{(2)}=h_1 n_1+h_2 n_2+
 J(\sigma_1^+\sigma_2^-+\sigma_2^+\sigma_1^-).
 \label{eq:four-state-vac}
\end{equation}

In the original basis a state in this block can contain a small photon amplitude.
For example, the inverse Schrieffer-Wolff transformation gives \(e^{-S}|10,0_{c}\rangle\simeq|10,0_{c}\rangle+(g_{1}/\delta_{1})|00,1_{c}\rangle\) to first order.
Our full-model calculations of Bell preparation and static gates start with the bare cavity vacuum and retain the photon states explicitly.

For Bell preparation we need only the single-excitation block of Eq.~\eqref{eq:four-state-vac}.
In the qubit basis \(\{|10\rangle,|01\rangle\}\) it reads
\begin{equation}
 H_{\rm eff}=\begin{pmatrix}h_1&J\\J&h_2\end{pmatrix}
   =\bar h I+J\tau_x+\frac{1}{2}\widetilde\Delta\tau_z .
 \label{eq:Heff}
\end{equation}
The Pauli matrices \(\tau_{x}\) and \(\tau_{z}\) act in this basis, and the mean frequency \(\bar{h}=(h_{1}+h_{2})/2\) contributes only a common phase.
We tune the bare frequency difference \(\Delta_q=\epsilon_1-\epsilon_2\).
Including the dispersive shifts gives the residual mismatch
\begin{equation}
 \widetilde\Delta=h_1-h_2=\Delta_q+
                    \frac{g_1^2}{\delta_1}-\frac{g_2^2}{\delta_2}.
 \label{eq:JD}
\end{equation}
Let \(\bar\delta=(\delta_1+\delta_2)/2\) be the mean detuning.
At equal bare frequencies, \(\delta_1=\delta_2=\bar\delta\), and unequal couplings leave a mismatch \((g_1^2-g_2^2)/\bar\delta\).
Tuning \(\Delta_q\) to cancel this mismatch restores exchange resonance.

To vary \(\Delta_q\) at fixed \(\bar\delta\), we write
\begin{equation}
\delta_1=\bar\delta+\frac{\Delta_q}{2},\qquad
\delta_2=\bar\delta-\frac{\Delta_q}{2}.
\label{eq:detunes}
\end{equation}
We denote the ratio of the weaker to the stronger coupling by \(r=g_{2}/g_{1}\), with \(0<r\le 1\).
In each frequency scan we fix \(r\) and \(\bar{\delta}\) and vary \(\Delta_{q}\).
The analytical estimates below use the regime with both qubits above the cavity (\(\delta_{1},\delta_{2}>0\)).
We also calculate the full dynamics at smaller detunings to test the dispersive approximation.

The ratio of the residual mismatch to twice the exchange matrix element in Eq.~\eqref{eq:Heff} is
\begin{equation}
\chi=\frac{\widetilde\Delta}{2J}.
\label{eq:chi}
\end{equation}
After removing the common energy, the Hamiltonian is \(H_{\mathrm{eff}}-\bar{h}I=J(\tau_{x}+\chi\tau_{z})\).
At equal bare frequencies, \(\widetilde\Delta=(g_{1}^{2}-g_{2}^{2})/\bar{\delta}\) and \(J=g_{1}g_{2}/\bar{\delta}\).
The common detuning cancels in their ratio.
At fixed \(\chi\), the populations evolve as functions of \(Jt\).
Changing \(J\) rescales the time without changing the maximum transferred population.

\section{Entanglement reachability and detuning compensation}
\subsection{Equal sharing of one excitation}
Starting with qubit 2 excited, we ask how much population can reach qubit 1.
Omitting the common energy \(\bar h\) leaves \(h=H_{\rm eff}-\bar h I\) to govern the transfer.
Since the two Pauli matrices anticommute, \(h^2=\Omega^2 I\) with \(\Omega=\sqrt{J^2+(\widetilde\Delta/2)^2}\). The propagator is \(I\cos(\Omega t)-ih\sin(\Omega t)/\Omega\). Its off-diagonal element gives the amplitude for transfer from qubit 2 to qubit 1,
\begin{equation*}
\bra{10}e^{-iht}\ket{01}
 =-i\frac{J}{\Omega}\sin(\Omega t).
\end{equation*}
Taking the squared modulus gives the transfer probability,
\begin{equation}
P_{10}(t)=\frac{J^2}{\Omega^2}\sin^2(\Omega t)
          =\frac{\sin^2(\Omega t)}{1+\chi^2}.
\label{eq:transfer}
\end{equation}
For a pure, coherent single-excitation state, equal qubit populations give a Bell state up to a relative phase.
The oscillation can reach \(P_{10}=1/2\) precisely when its maximum is at least one half, giving \(|\chi|\le1\).

For a pure state in the single-excitation subspace, the concurrence is \(C=2\sqrt{P_{10}(1-P_{10})}\)~\cite{Wootters1998}.
Maximizing it over time yields
\begin{equation}
C_{\max}(\chi)=\begin{cases}
1,&|\chi|\le1,\\
\dfrac{2|\chi|}{1+\chi^2},&|\chi|>1.
\end{cases}
\label{eq:Cmax}
\end{equation}
Within the accessible interval the two populations reach equal weights.
Outside it, the excitation never transfers far enough to balance the two amplitudes.
For equal bare frequencies, \(\chi=(1-r^2)/(2r)\), and Eq.~\eqref{eq:Cmax} recovers the threshold \(r\ge\sqrt2-1\)~\cite{Dey2025}.
Tuning the bare frequency difference replaces this coupling threshold by the mismatch criterion \(|\chi|\le1\). This derivation assumes an initially empty cavity, since finite initial photon occupation can change the entanglement threshold~\cite{Dey2026}.

\begin{figure}[tb]
\centering\includegraphics[scale=1.0071]{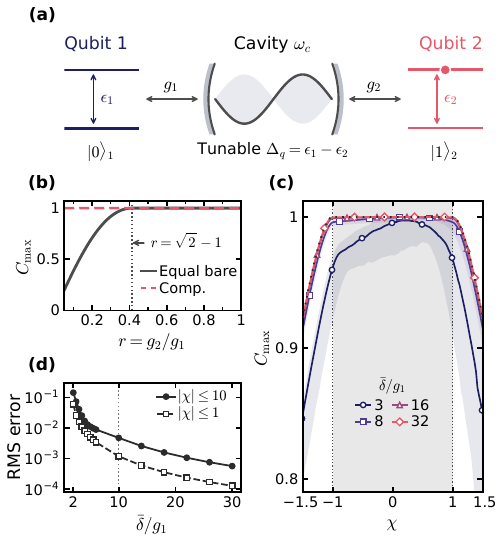}
\caption{Maximum concurrence for an initial excitation on the weaker qubit (filled dot), with the cavity in vacuum. (a) The schematic shows the fixed couplings \(g_1,g_2\) and the tunable bare frequency difference \(\Delta_q=\epsilon_1-\epsilon_2\). (b) Equal bare frequencies (gray solid) and compensation (rose dashed) at \(\bar\delta=20g_1\). At each \(r\), both maxima use the time window \([0,4\pi/|J_{\rm comp}|]\), where \(J_{\rm comp}\) is the exchange at the offset giving \(\chi=0\) [Eq.~\eqref{eq:comp}]. The dotted line marks \(r=\sqrt2-1\). (c) Marked curves give the medians and matching shaded bands span the 5th--95th percentiles of the full-model maxima, grouped by \(\chi\) across coupling ratios and bare frequency differences at each mean detuning. The black dotted curve gives Eq.~\eqref{eq:Cmax}. The gray vertical band marks the equal-sharing window \(|\chi|\le1\). (d) Root-mean-square deviations of the medians from theory over \(|\chi|\le10\) (filled circles) and \(|\chi|\le1\) (open squares). The guide marks \(\bar\delta=10g_1\).}
\label{fig:reach}
\end{figure}

In the full model at \(\bar\delta=20g_1\) and equal bare frequencies, the peak concurrence over the simulated time window rises toward unity as the sampled coupling ratio approaches the effective-model threshold \(r=\sqrt{2}-1\) [Fig.~\ref{fig:reach}(b)]. At \(r=0.05\), tuning the bare frequency offset to cancel the mismatch (\(\chi=0\)) raises the maximum concurrence from 0.19851 to 0.99892 over the same time interval. At the first equal-sharing time predicted below [Eq.~\eqref{eq:first-sharing}], \(g_1t_*=314.16\), the concurrence already reaches 0.99891. In the scans of the bare frequency difference [Fig.~\ref{fig:reach}(c)], the largest departures from the effective plateau occur at small mean detuning, where the cavity can retain an appreciable share of the excitation. At \(\bar\delta=10g_1\), the root-mean-square (RMS) deviation of the binned medians from Eq.~\eqref{eq:Cmax} is 0.00477 over \(|\chi|\le10\) and 0.00119 inside the equal-sharing window [Fig.~\ref{fig:reach}(d)]. Appendix~\ref{app:controls} gives the peak search and binning.
\subsection{Compensation frequency, interval, and time}
For fixed \(r\) and \(\bar\delta\), tuning \(\Delta_q\) changes the residual mismatch.
The compensation condition
\begin{equation}
\widetilde\Delta(\Delta_q)=\Delta_q+\frac{g_1^2}{\bar\delta+\frac{\Delta_q}{2}}
-\frac{g_2^2}{\bar\delta-\frac{\Delta_q}{2}}=0
\label{eq:comp}
\end{equation}
sets \(\chi=0\) and allows complete population transfer in the effective model.
For \(|\Delta_q|\ll\bar\delta\), its root is
\begin{equation}
\Delta_q^{\rm comp}\simeq-\frac{g_1^2-g_2^2}{\bar\delta}.
\label{eq:compapprox}
\end{equation}
For two qubits detuned above the cavity, the more strongly coupled qubit has the larger positive shift. Its bare frequency must therefore be lower at compensation. The solution of Eq.~\eqref{eq:comp} is unique on the dispersive branch around equal bare frequencies (Appendix~\ref{app:frequency}).

At the two edges of the equal-sharing interval, \(|\chi|=1\), and the boundary frequencies \(\Delta_q^\pm\) satisfy
\begin{equation}
\widetilde\Delta(\Delta_q^\pm)=\pm2|J(\Delta_q^\pm)|.
\label{eq:edges}
\end{equation}
The superscripts denote the sign of the residual mismatch (\(\chi=\pm1\)). Keeping the leading terms in \(\Delta_q/\bar\delta\) gives
\begin{equation*}
 \Delta_q^\pm \simeq -\frac{g_1^2-g_2^2}{\bar\delta}
                       \pm\frac{2g_1g_2}{\bar\delta}.
\end{equation*}
Their difference gives the full width,
\begin{equation}
 W \equiv \Delta_q^+-\Delta_q^- \simeq \frac{4g_1g_2}{\bar\delta}.
\label{eq:leading-edges}
\end{equation}
To this order the difference of the squared couplings sets the midpoint and their product sets the width. We use the roots of Eqs.~\eqref{eq:comp} and~\eqref{eq:edges} for the numerical comparisons.

The preparation time follows from the exchange oscillation in Eq.~\eqref{eq:transfer}. Taking the earliest solution of \(P_{10}(t_*)=1/2\) gives
\begin{equation}
 t_*=\frac{1}{\Omega}\arcsin\sqrt{\frac{1+\chi^2}{2}},
 \qquad |\chi|\le 1 .
 \label{eq:first-sharing}
\end{equation}
At compensation the receiving qubit first holds half the excitation at \(t_*^{\rm comp}=\pi/(4|J|)\), halfway to complete transfer. At either boundary, \(\Omega=\sqrt{2}|J|\) and the population first reaches one half at its maximum, \(t_*=\pi/(2\Omega)\). In each expression \(J\) is evaluated at the corresponding frequency. The interval therefore specifies where equal sharing is possible when the stopping time can be chosen at each frequency.

For large positive \(\bar\delta\), the full width in angular frequency and the first equal-sharing time at compensation obey \(W t_*^{\rm comp}\simeq\pi\). At fixed \(g_1\) and \(\bar\delta\), reducing \(g_2\) by a factor of two halves the width and doubles the preparation time to leading order. As \(g_2\) tends to zero, the window closes even though the shifted frequencies can still coincide. Locating a narrow window also demands a more accurate frequency prediction. The omitted fourth-order shift of order \(g_1^4/\bar\delta^3\) is a fraction of order \((g_1/\bar\delta)^2/(2r)\) of the leading half-width for \(r\ll1\). Higher-order corrections or spectroscopic calibration can then matter even when both qubits are dispersive.
\subsection{Bell preparation in the full cavity dynamics}

\begin{figure}[tb]
\centering\includegraphics[scale=1.0071]{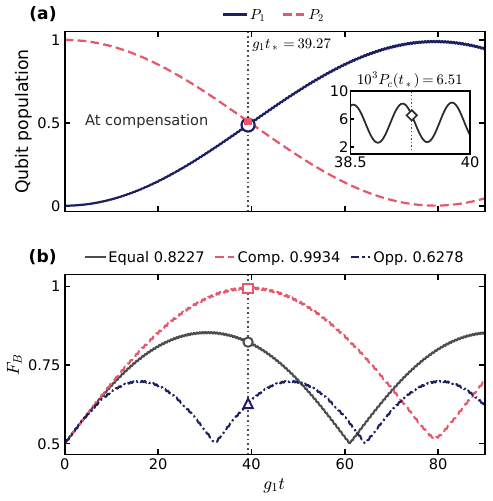}
\caption{Dynamics from an excitation on qubit 2 with the cavity in vacuum, at \(r=0.2\) and \(\bar\delta=10g_1\). (a) Qubit populations at the compensation frequency. The open circle and filled square mark \(P_1=0.4864\) and \(P_2=0.5071\) at the predicted first equal-sharing time \(g_1t_*=39.27\) (vertical dotted lines). The inset resolves \(10^3P_c\) against \(g_1t\) around this time. The diamond gives the instantaneous photon population. (b) Phase-optimized Bell fidelity at equal bare frequencies (gray solid), compensation (rose dashed) and the opposite offset (indigo dash-dotted). The markers and legend values give the three fidelities at the same \(t_*\).}
\label{fig:dynamics}
\end{figure}

At the equal-sharing time predicted by the effective model, part of the excitation may still be in the cavity. The exact single-excitation state has the form
\begin{equation}
\ket{\Psi}=c_1\ket{10,0_c}+c_c\ket{00,1_c}+c_2\ket{01,0_c}.
\label{eq:full-state}
\end{equation}
Tracing out the cavity gives a qubit ground-state component \(|c_c|^2\ket{00}\!\bra{00}\) in the two-qubit density matrix \(\rho_q\), together with the single-excitation block.
The resulting concurrence is \(C=2|c_1c_2|\) (Appendix~\ref{app:fidelity}). With \(P_c=|c_c|^2\), the fidelity with the Bell state of optimal relative phase is
\begin{equation}
F_B=\max_\varphi\langle\Psi_\varphi|\rho_q|\Psi_\varphi\rangle
=\frac{1}{2}(1-P_c+C),
\label{eq:bell}
\end{equation}
where \(\ket{\Psi_\varphi}=(\ket{10}+e^{i\varphi}\ket{01})/\sqrt2\).
Thus Bell preparation requires both balanced coherent amplitudes and a small residual cavity population.

At \(r=0.2\) and \(\bar\delta=10g_1\), equal bare frequencies give \(|\chi|\simeq2.4\), outside the accessible interval.
The predicted compensation offset is \(\Delta_q^{\rm comp}=-0.09650g_1\), between the equal-sharing boundaries \(\Delta_q^-=-0.13672g_1\) and \(\Delta_q^+=-0.05629g_1\) of Eq.~\eqref{eq:edges}. At this frequency \(\chi=0\), while reversing the sign of the bare frequency offset raises \(|\chi|\) to about 4.8.
At the predicted time \(g_1t_*=39.27\) the two qubits share the excitation to within 0.021 in population [Fig.~\ref{fig:dynamics}(a)]. The inset resolves the fast cavity oscillation and gives \(P_c(t_*)=0.00651\). These populations yield \(F_B=0.9934\) at compensation. At this same \(t_*\), the fidelity is 0.8227 for equal bare frequencies and 0.6278 for the opposite offset [Fig.~\ref{fig:dynamics}(b)].

Exciting the stronger qubit at the same compensated frequency and time gives \(F_B=0.9712\). The transfer probability is 0.48635 in either direction because the static propagator of the real symmetric \(H_1\) is symmetric. At \(t_*\) the cavity retains a population of 0.00651 for the weaker-qubit input and 0.02875 for the stronger-qubit input. With the same transferred population, this leaves different populations on the initially excited qubit. The fast cavity oscillations need not reach a minimum at the time set by the slower exchange. The difference matters when the same control must operate on arbitrary inputs.

\begin{figure}[tb]
\centering\includegraphics[scale=1.0071]{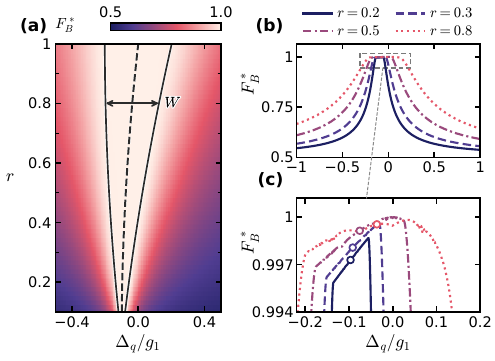}
\caption{Peak Bell fidelity \(F_B^*\) for excitation of the weaker qubit at \(\bar\delta=10g_1\), maximized at each frequency over \([0.5,2.5]t_B\) with \(t_B=\pi/(4|J|)\). (a) Solid curves bound the effective equal-sharing window, the dashed curve marks compensation, and the arrow spans \(W\) at \(r=0.8\). (b) Full frequency cuts for the four coupling ratios in the legend. The dashed box marks the peak region. (c) The same cuts on an expanded scale. Open circles mark compensation.}
\label{fig:map}
\end{figure}

Figure~\ref{fig:dynamics} compares the three offsets at a common time. In Fig.~\ref{fig:map}(a) we instead find the peak Bell fidelity \(F_B^*\) for the weaker-qubit input at each frequency and compare it with the predicted window. We vary the stopping time over \([0.5,2.5]t_B\), where \(t_B=\pi/(4|J|)\) uses the exchange at that frequency. The compensation line follows the high-fidelity band. As the weaker coupling increases, the two boundaries move farther apart, as expected from Eq.~\eqref{eq:leading-edges}. At \(r=0.8\), for example, the two roots of Eq.~\eqref{eq:edges} give \(W=0.323g_1\).

The four cuts in Fig.~\ref{fig:map}(b) show how the fidelity falls on either side of the window. The enlargement in Fig.~\ref{fig:map}(c) resolves the comparatively flat peak tops. At compensation the peak fidelity ranges from 0.99728 at \(r=0.2\) to 0.99954 at \(r=0.8\). The maximum on a frequency cut can lie away from compensation. At \(r=0.2\) it occurs at \(\Delta_q/g_1=-0.05560\), near the upper boundary, and gives \(F_B^*=0.99868\).

\section{The half-exchange gate and return to the cavity vacuum}
\label{sec:gate}
\subsection{From equal sharing to a four-state gate}

Bell preparation tests only a single input state.
A gate must also give the correct relative phases for superpositions involving $|00\rangle$ and $|11\rangle$.
In the computational basis $(|00\rangle,|10\rangle,|01\rangle,|11\rangle)$, the resonant exchange acts only on the middle pair.
Our target is its operation at $Jt=\pi/4$,
\begin{equation}
U_{\mathrm{tar}}=1\oplus\frac{1}{\sqrt{2}}\begin{pmatrix}1&-i\\ -i&1\end{pmatrix}\oplus 1.
\label{eq:exchange}
\end{equation}
The two outer entries leave the ground and doubly excited states unchanged.
This half-exchange gate is locally equivalent to $\sqrt{i\mathrm{SWAP}}$.
Hijano et al. studied this gate for driven qubits coupled through a harmonic oscillator~\cite{Hijano2025}.

The vacuum Hamiltonian in Eq.~\eqref{eq:four-state-vac} gives energies $0$ and $h_{1}+h_{2}=2\bar{h}$ to $|00\rangle$ and $|11\rangle$.
Rotating both qubits at $\bar{h}$ subtracts $\bar{h}(n_{1}+n_{2})$ from Eq.~\eqref{eq:four-state-vac}, leaving both states at zero energy to second order.
For positive $J$, the first equal-sharing time gives the single-excitation block
\begin{equation}
U_{1}(t_{*})=\frac{1}{\sqrt{2}}\begin{pmatrix}e^{i\phi}&-i\\ -i&e^{-i\phi}\end{pmatrix}.
\label{eq:balanced-block}
\end{equation}
Here $\phi$ is the phase of the amplitude remaining on the initially excited first qubit.
The pair of local $Z$ rotations $Z_{1}(\theta)Z_{2}(-\theta)$, with $Z(\theta)=e^{-i\theta\sigma_{z}/2}$, multiplies the two single-excitation basis states by opposite phases.
Applying it with $\theta=-\phi/2$ on both sides of the exchange cancels the diagonal phases while leaving the transfer amplitudes and the states $|00\rangle$ and $|11\rangle$ unchanged.
The rotation at the mean frequency is also local (Appendix~\ref{app:half}).
Each frequency in the equal-sharing interval therefore implements the same four-state gate after its own time and phase calibration.

In the full model, the cavity can retain photons and $|11\rangle$ acquires its own complex return amplitude.
We therefore ask with what probability the cavity returns to vacuum and how closely the qubit operation in the vacuum branch matches the target gate.

\subsection{What limits the gate after compensation?}

\begin{figure}[t]
\centering\includegraphics[scale=1.00594]{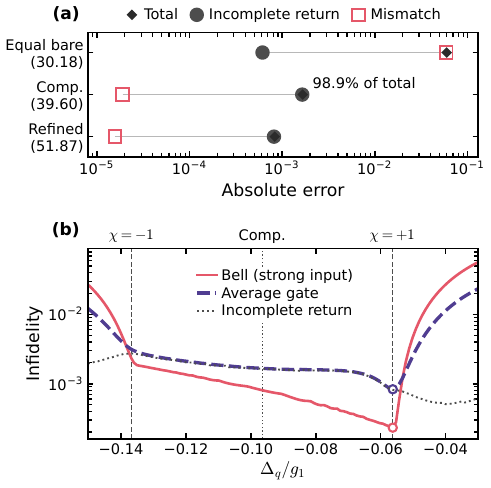}
\caption{Static gate errors at \(r=0.2\) and \(\bar\delta=10g_1\). (a) Diamonds give the total error in Eq.~\eqref{eq:ledger}, circles the incomplete-return contribution, and squares the gate mismatch. Parentheses give \(g_1T\). (b) Phase-optimized Bell infidelity for \(\ket{10,0_c}\) (solid) and average gate infidelity (dashed), each minimized over \([0.5,1.5]t_B\) at each frequency. Open circles mark the sampled minima. The dotted curve gives the incomplete-return contribution at the selected gate time.}
\label{fig:gate}
\end{figure}

Consider $r=0.2$ and $\bar{\delta}=10g_{1}$ at equal bare frequencies.
We choose the duration that maximizes the static gate fidelity over $[0.5,1.5]t_{B}$ [Fig.~\ref{fig:gate}].
The mean vacuum return probability at that time is 0.9992, yet the gate fidelity is only 0.9403.
This gap points primarily to amplitude and phase mismatch in the vacuum branch rather than to residual photons.
For the input $|10,0_{c}\rangle$, the vacuum branch carries the amplitudes for both $|10\rangle$ and $|01\rangle$.
The ratio of their magnitudes and their relative phase determine the qubit state in that branch.
The one-photon branch leaves the qubits in $|00\rangle$.
Tracing out the cavity combines the two branches incoherently, as in the Bell-state calculation.
With two initial excitations, the final cavity can also hold two photons.

For a cavity initially in vacuum, the qubit operator associated with $n$ final photons is $K_{n}={}_{c}\langle n|e^{-iHt}|0\rangle_{c}$.
Tracing out the cavity gives the reduced qubit operation,
\begin{equation}
\mathcal{E}(\rho)=\sum_{n}K_{n}\rho K_{n}^{\dagger}.
\label{eq:channel}
\end{equation}
Local $Z$ rotations before and after the operation give $K_{n}^{\prime}=D_{\mathrm{out}}K_{n}D_{\mathrm{in}}$.
Each $D$ is a product of two single-qubit $Z$ rotations.
The four angles are chosen to maximize the average gate fidelity~\cite{Nielsen2002},
\begin{equation}
F_{\mathrm{avg}}=\frac{1}{20}\Bigl[\sum_{n}\mathrm{Tr}(K_{n}^{\dagger}K_{n})+\sum_{n}|\mathrm{Tr}(U_{\mathrm{tar}}^{\dagger}K_{n}^{\prime})|^{2}\Bigr].
\label{eq:fidelity}
\end{equation}
This quantity averages uniformly over all pure two-qubit inputs, summing over all cavity outcomes with a single set of four local angles at each detuning and duration.
For the two-level model, the first sum equals four.
Each trace in the second sum adds the overlaps of actual and ideal amplitudes for the four computational inputs before its modulus is squared.
Relative phases between inputs thus affect the fidelity even when their output populations agree.

To see why the fidelity can be low even when the cavity returns nearly to vacuum, we separate the probability of cavity vacuum return from the mismatch of the qubit amplitudes in the vacuum branch.
For a computational input $|x\rangle$, the probability that the cavity returns to vacuum is $\|K_{0}|x\rangle\|^{2}$.
Averaging over the four inputs gives
\begin{equation}
\bar{P}_{0}=\frac{1}{4}\mathrm{Tr}(K_{0}^{\dagger}K_{0}).
\label{eq:return}
\end{equation}
If $n>0$ photons remain, $K_{n}$ lowers the qubit excitation number by $n$, whereas $U_{\mathrm{tar}}$ preserves it.
Thus only $K_{0}^{\prime}$ contributes to the trace overlap in Eq.~\eqref{eq:fidelity}.
We decompose $K_{0}^{\prime}=AU_{\mathrm{tar}}+R$ with $A=\mathrm{Tr}(U_{\mathrm{tar}}^{\dagger}K_{0}^{\prime})/4$.
The component $AU_{\mathrm{tar}}$ acts as the target gate multiplied by the complex amplitude $A$.
The residual $R$ captures the amplitude and phase mismatch, with $\mathrm{Tr}(U_{\mathrm{tar}}^{\dagger}R)=0$.
For the lossless static two-level gate, excitation conservation and trace preservation combine with this decomposition to give the exact identity
\begin{equation}
1-F_{\mathrm{avg}}=\frac{4}{5}(1-\bar{P}_{0})+\varepsilon_{\rm match},
\label{eq:ledger}
\end{equation}
where the residual $R$ contributes the mismatch term
\begin{equation}
\varepsilon_{\rm match}=\frac{1}{5}\|R\|^{2},
\label{eq:mismatch}
\end{equation}
with the Hilbert-Schmidt norm $\|M\|^{2}=\mathrm{Tr}(M^{\dagger}M)$.
Appendix~\ref{app:fidelity} derives Eq.~\eqref{eq:ledger} from the average over input states.
The first term in Eq.~\eqref{eq:ledger} sets the fidelity ceiling $F_{\mathrm{avg}}\le(1+4\bar{P}_{0})/5$ for a given vacuum return.

Figure~\ref{fig:gate}(a) shows that at equal bare frequencies, the mismatch term $\varepsilon_{\rm match}$ contributes $5.91\times 10^{-2}$ to the error.
Compensation raises the average gate fidelity from 0.9403 to 0.9983 even though the mean vacuum return probability falls slightly, from 0.9992 to 0.9979.
In the vacuum branch, the qubit amplitudes now match $U_{\mathrm{tar}}$ closely enough that incomplete vacuum return accounts for 98.9\% of the remaining error.
Numerically refining the frequency and duration further raises the fidelity by $8.34\times 10^{-4}$ (to 0.9992), while lengthening the gate by 31\%.

To test whether higher-order dispersive shifts limit the second-order compensation point, we retain the exact shift of each qubit coupled separately to the cavity.
For positive detuning, the qubit-like dressed frequency in the rotating frame is $(\delta_{i}+\sqrt{\delta_{i}^{2}+4g_{i}^{2}})/2$.
Its expansion is $h_{i}+O(g_{i}^{4}/\delta_{i}^{3})$.
Matching these two single-qubit dressed frequencies gives $\Delta_{q}/g_{1}=-0.09551$, about 2.5\% of the window half-width away from the second-order compensation point.
Using this frequency offset changes the gate fidelity by less than $10^{-5}$.

Figure~\ref{fig:gate}(b) compares the full-gate and Bell-state infidelities across $\Delta_{q}$.
Here we use the stronger-qubit input $|10,0_{c}\rangle$ for the Bell test and select the Bell and gate times independently.
At $\bar{\delta}=10g_{1}$, the Bell and gate infidelities reach their sampled minima at $\Delta_{q}/g_{1}=-0.05626$, close to the $\chi=+1$ boundary at $-0.05629$.
Their optimal times differ, however, with $g_{1}t=53.07$ for Bell preparation and 51.87 for the gate.
At $\bar{\delta}=20g_{1}$, even the frequencies that minimize the two errors differ (Appendix~\ref{app:controls}).
A single-input Bell test thus locates a favorable frequency region without fixing the full gate calibration.

Along the gate-error curve in Fig.~\ref{fig:gate}(b), incomplete vacuum return accounts for 98.2\% of the error at the $\chi=+1$ boundary.
Outside the equal-sharing window, at $\Delta_{q}/g_{1}=-0.03$, its share falls to 2.6\% as the mismatch term $\varepsilon_{\rm match}$ again dominates.

\subsection{Timing the cavity return}

At either boundary $\Delta_{q}^{\pm}$ of the equal-sharing window [Eq.~\eqref{eq:edges}], the receiving qubit reaches one half of the excitation at a turning point.
To see the difference from compensation, expand Eq.~\eqref{eq:transfer} about the corresponding first equal-sharing time $t_{*}$.
For a small time displacement $\tau=t-t_{*}$,
\begin{equation}
P_{10}(t_{*}+\tau)=\begin{cases}\dfrac{1}{2}+|J|\tau+O((J\tau)^{3}), & \chi=0,\\[6pt] \dfrac{1}{2}-(J\tau)^{2}+O((J\tau)^{4}), & |\chi|=1.\end{cases}
\label{eq:boundary-time}
\end{equation}
At the boundary, the transferred population changes only quadratically with a small timing shift.
Adjusting the stopping time on either side of $t_{*}$ can therefore bring the cavity closer to vacuum while the qubit populations remain nearly equal.
Both boundaries have this quadratic timing dependence.
Which boundary yields the higher gate fidelity can switch as $r$ varies, because both incomplete vacuum return and $\varepsilon_{\rm match}$ enter Eq.~\eqref{eq:ledger} (Appendix~\ref{app:controls}, Fig.~\ref{fig:edges}).
For the example in Fig.~\ref{fig:gate}, the refined gate near the $\chi=+1$ boundary lasts 31\% longer than the gate at compensation.
We next ask whether this fidelity gain survives the extra exposure to loss.

\section{Detuning compensation under weak loss}
\label{sec:loss}
\begin{figure}[tb]
\centering\includegraphics[scale=1.00594]{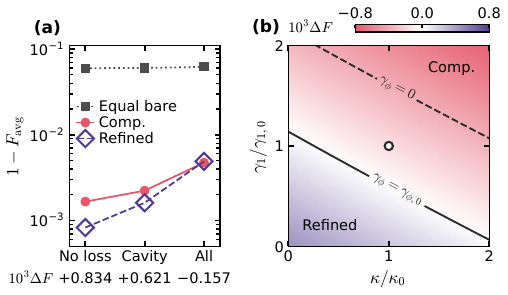}
\caption{Static gates under weak loss, with the calibrations of Fig.~\ref{fig:gate}(a). (a) Infidelity with no loss, cavity loss alone, or all reference rates. Lines guide the eye. Numbers below the labels give \(10^3\Delta F\), where \(\Delta F=F_{\rm ref}-F_{\rm comp}\) is the fidelity of the refined gate minus that at compensation. (b) Color gives \(10^3\Delta F\) at \(\gamma_\phi=\gamma_{\phi,0}\). Zero-gain boundaries are shown at reference (solid) and zero (dashed) pure dephasing. Refinement is favored below each boundary. The circle marks the reference rates, \(\kappa_0/g_1=0.002\) and \(\gamma_{1,0}/g_1=\gamma_{\phi,0}/g_1=4\times10^{-5}\).}
\label{fig:loss}
\end{figure}

We compare the three static controls under loss using their lossless calibrations. At \(r=0.2\) and \(\bar\delta=10g_1\), we take the equal bare frequency, second-order compensation, and numerically refined settings of Fig.~\ref{fig:gate}(a). Each retains its own lossless duration \(T\) and local \(Z\) rotations.
With the cavity initially in vacuum, the joint state obeys
\begin{align}
\dot\rho={}&-i[H_{\rm rot},\rho]+\kappa\D[a]\rho\nonumber\\
&+\sum_i\left(\gamma_1\D[\sigma_i^-]\rho+2\gamma_\phi\D[n_i]\rho\right),
\label{eq:master}
\end{align}
where \(\D[L]\rho=L\rho L^\dagger-\{L^\dagger L,\rho\}/2\).
Here \(\kappa\) is the photon loss rate, \(\gamma_1\) is the qubit relaxation rate, and \(\gamma_\phi\) is the pure dephasing rate of an isolated qubit coherence.
We trace out the cavity at \(T\) and evaluate the average gate fidelity of the resulting two-qubit channel (Appendix~\ref{app:fidelity}).
As reference rates, we take \(\kappa_0/g_1=0.002\) and \(\gamma_{1,0}/g_1=\gamma_{\phi,0}/g_1=4\times10^{-5}\).

Figure~\ref{fig:loss}(a) shows that compensation retains a fidelity advantage of \(5.72\times10^{-2}\) over equal bare frequencies at the combined reference rates. The smaller gain from refining the frequency and duration is more sensitive to loss.

The refined gate leaves fewer photons in the cavity at its end. Averaged over the four computational inputs, the final occupation falls from \(2.07\times10^{-3}\) at compensation to \(1.03\times10^{-3}\). Photons can escape at any earlier time, however. To first order in \(\kappa\), the mean number of emitted photons is \(\kappa\int_0^T\bar n_c(t)\,dt\), where \(\bar n_c(t)\) is the input-averaged lossless cavity occupation. The two gates have nearly the same time-averaged occupation, about 0.0101. The longer duration therefore raises \(g_1\int_0^T\bar n_c(t)\,dt\) from 0.400 to 0.522.

This extra photon loss narrows the refined gate's fidelity advantage from \(8.34\times10^{-4}\) without loss to \(6.21\times10^{-4}\) with cavity loss alone, whereas with all three reference rates it trails by \(1.57\times10^{-4}\) [Fig.~\ref{fig:loss}(a)]. At the reference cavity loss rate, Fig.~\ref{fig:loss}(b) shows how much relaxation the refined gate can tolerate before it loses its lead. The two fidelities cross at \(\gamma_1=0.593\,\gamma_{1,0}\) with reference pure dephasing and at \(\gamma_1=1.604\,\gamma_{1,0}\) without pure dephasing. Above each threshold, dissipation during the longer gate outweighs the gain from improved cavity return.

\section{A pulsed gate with two tunable transmons}
\label{sec:experiment}

In the static protocol the logical inputs are bare qubit states with the cavity in vacuum.
In a pulsed device the qubits remain coupled to the bus at idle, and the idle eigenstates used for the logical encoding can contain photons.
At the end of the pulse, we project onto the subspace spanned by these idle states.
In both protocols we compare the amplitudes and relative phases after projection with those required by the target gate.

\subsection{Two-level circuit and timing from populations}

\begin{figure}[t]
\centering\includegraphics[scale=1.00594]{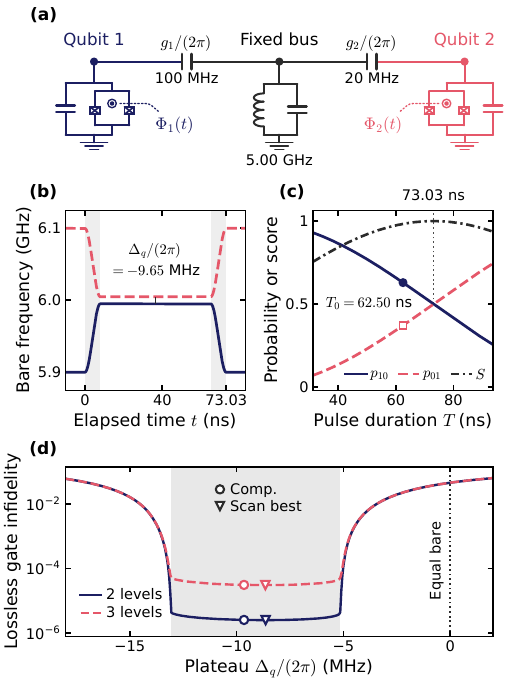}
\caption{Calibration of a pulsed exchange gate at \(\bar\delta/(2\pi)=1.00~\mathrm{GHz}\). (a) Two independently flux-tuned transmons couple to a fixed bus. (b) Bare qubit frequencies through the 7.96~ns ramps (shaded) and the compensated plateau. (c) Simulated final populations for \(\ket{10_L}\) and score \(S\) averaged over both single-excitation inputs. Symbols mark the static estimate, and the dotted line the calibrated duration. (d) Lossless average logical gate infidelity versus plateau frequency for two and three levels per transmon. Each of the 401 frequencies uses a population-calibrated duration. The vertical dotted line marks equal bare frequencies (\(0~\mathrm{MHz}\)), circles mark analytic compensation, and inverted triangles mark each model's refined minimum. In the shaded interval both errors are at most twice their respective values at compensation.}
\label{fig:scheme}
\end{figure}

The compensation frequency in Eq.~\eqref{eq:comp} can be predicted from the couplings and mean detuning before a pulse duration is chosen.
We compare this prediction with a plateau at equal bare frequencies, timing both pulses from single-excitation populations.
Table~\ref{tab:device} gives an illustrative design with a fivefold coupling imbalance.
In Fig.~\ref{fig:scheme}(a) two transmons couple through fixed capacitors to one microwave resonator.
Separate flux lines tune the two qubits~\cite{DiCarlo2009}.
Shifting the two bare frequencies in opposite directions tunes $\Delta_{q}$ at fixed $\bar{\delta}$.
Fits to the qubit-cavity spectra give $g_{1}$, $g_{2}$ and the bare frequencies as functions of bias~\cite{Majer2007,DiCarlo2009}.
These bare frequencies enter Eq.~\eqref{eq:comp}, which already includes the second-order dispersive shifts.
We first treat each transmon as a two-level system in $H_{\mathrm{rot}}(t)$, with the two detunings following the applied biases.

\begin{table}[t]
\caption{Proposed circuit settings. The three predicted plateau differences follow the order of the mean detunings above them. Figures~\ref{fig:scheme} and~\ref{fig:preturn} use the middle setting.}
\label{tab:device}
\begin{ruledtabular}
\begin{tabular}{lc}
Quantity & Setting\\
\hline
Bus frequency \(\omega_c/(2\pi)\) & \(5.00\) GHz\\
Couplings \((g_1,g_2)/(2\pi)\) & \((100,20)\) MHz\\
Anharmonicities \((\alpha_1,\alpha_2)/(2\pi)\) & \((-400,-440)\) MHz\\
Idle difference \(\Delta_q/(2\pi)\) & \(-200\) MHz\\
Mean detuning \(\bar\delta/(2\pi)\) & \(0.90,\ 1.00,\ 1.10\) GHz\\
Plateau \(\Delta_q^{\rm comp}/(2\pi)\) & \(-10.74,-9.65,-8.77\) MHz\\
Duration \(t_r\) of one edge & \(3.18\) or \(7.96\) ns\\
\end{tabular}
\end{ruledtabular}
\end{table}

The couplings remain on between pulses.
A bare excitation can therefore exchange amplitude with the cavity even at idle.
An idle eigenstate only accumulates phase.
We therefore choose four such states for preparation and readout, labeling them $|\mu_{L}\rangle$ ($\mu=00,10,01,11$) by tracking them continuously from $|\mu,0_{c}\rangle$ as the couplings in the idle Hamiltonian are increased from zero to $g_{1}$ and $g_{2}$.
The tracking labels the states while the physical pulse varies only the frequencies.
At the end of the pulse we project onto the same four idle states.
Any photon component of an idle eigenstate is part of the dressed logical state rather than leakage, yet it can still decay through the cavity.

At the middle setting in Table~\ref{tab:device}, compensation requires $\Delta_{q}/(2\pi)=-9.65$~MHz.
The strongly coupled qubit starts at 5.900~GHz and reaches 5.9952~GHz.
The other moves from 6.100 to 6.0048~GHz.
The larger upward dispersive shift of the first qubit accounts for its lower bare frequency on the plateau.
For the parameters in Table~\ref{tab:device}, the two-level counter-rotating frequency scale $g_{1}^{2}/(\epsilon_{1}+\omega_{c})\simeq 2\pi\times 0.9$~MHz~\cite{Zueco2009} is smaller than the predicted window half-width $2\pi\times 4.0$~MHz.
A more precise device prediction would require fitting the spectra and the exchange with the same multilevel model.

The two bare frequencies follow half-cosine ramps to the plateau and return to idle along the same paths [Fig.~\ref{fig:scheme}(b)].
The total duration $T=2t_{r}+t_{\mathrm{hold}}$ combines the two ramps of duration $t_{r}$ with a plateau hold time $t_{\mathrm{hold}}$.
Appendix~\ref{app:controls} gives the waveform.
A Ramsey measurement can check the delivered frequency transients on chip~\cite{Rol2020}.

To select the duration, we simulate a lossless pulse from each of the two initial states $|10_{L}\rangle$ and $|01_{L}\rangle$ and record the final logical populations $p_{10}$ and $p_{01}$.
For each preparation the population score is $(\sqrt{p_{10}}+\sqrt{p_{01}})^{2}/2$.
For coherent amplitudes this is the largest Bell overlap obtainable by a relative phase rotation.
It reaches one when both outputs have probability one half.
We select the duration that maximizes the mean score $S(T)$ over the two inputs.
Each point in Fig.~\ref{fig:scheme}(c) uses a separate pulse with a different hold time.
At the compensated plateau the static estimate is $T_{0}=\pi/(4|J|)=62.50$~ns.
With this total duration, more than half of the excitation still remains on the initial qubit.
Scanning $T$ from $T_{0}/2$ to $3T_{0}/2$ with 7.96~ns ramps gives a maximum score at 73.03~ns, near the population crossing.
Exchange during the ramps accounts for part of the transfer, leaving a hold time of 57.12~ns, shorter than $T_{0}$.

\subsection{Dressed-state return and two-level gate performance}

Single-excitation populations fix the duration of each pulse.
To determine how it acts on a superposition of all four inputs, we now evaluate the full operation within the idle logical subspace.

To evaluate the logical gate fidelity, write $V=\sum_{\mu}|\mu_{L}\rangle\langle\mu|$ for the idle encoding and $U(T)$ for the joint lossless propagator.
Projecting the evolution onto the idle logical subspace yields the logical block $K_{L}=V^{\dagger}U(T)V$.
For a normalized logical input $|\psi\rangle$, the retained population is $\|K_{L}|\psi\rangle\|^{2}$.
The overlap of the block with $U_{\mathrm{tar}}$ tests the logical operation.
With $K_{L}^{\prime}=D_{\mathrm{out}}K_{L}D_{\mathrm{in}}$ and the same class of local $Z$ rotations as in Eq.~\eqref{eq:fidelity}, the average logical fidelity~\cite{Pedersen2007} is
\begin{equation}
F_{\mathrm{avg}}^{L}=\frac{1}{20}\Bigl[\mathrm{Tr}(K_{L}^{\dagger}K_{L})+\max_{D_{\mathrm{in}},D_{\mathrm{out}}}|\mathrm{Tr}(U_{\mathrm{tar}}^{\dagger}K_{L}^{\prime})|^{2}\Bigr].
\label{eq:pulsed-fidelity}
\end{equation}
The final population outside the logical subspace, averaged over the four logical basis inputs, gives the mean leakage~\cite{Wood2018},
\begin{equation}
L=1-\frac{1}{4}\mathrm{Tr}(K_{L}^{\dagger}K_{L}).
\label{eq:pulsed-leak}
\end{equation}
The unnormalized block counts leakage as gate error.
For a lossy pulse, we encode each of the sixteen logical matrix units with $V$, evolve the master equation along the full waveform, and project onto the same idle states.
We use the resulting logical channel to compute the average logical gate fidelity (Appendix~\ref{app:fidelity}).

Figure~\ref{fig:scheme}(d) compares the equal-frequency reference, analytic compensation, and the minimum found in the plateau scan.
The three-level curve uses the model introduced in Sec.~\ref{sec:multilevel}.
In the two-level rotating-wave model, moving from 0 to $-9.65$~MHz reduces the lossless gate error from $4.52\times 10^{-2}$ to $2.57\times 10^{-6}$.
Moving on to the scan minimum at $-8.64$~MHz shortens the pulse from 73.03 to 72.48~ns and lowers the error by only $4.0\times 10^{-8}$.
With the duration and local $Z$ phases calibrated at each plateau frequency, both models stay within twice their respective errors at compensation over a 7.90~MHz span of sampled frequencies.
This interval tests the full pulsed gate.
The static window in Eq.~\eqref{eq:edges} instead specifies where the two qubits can share a single excitation equally.
With the lossless durations and phases retained, the reference loss rates of Sec.~\ref{sec:loss} [$\kappa/(2\pi)=0.20$~MHz and $T_{1}=T_{\phi}\simeq 40~\mu\mathrm{s}$] give two-level errors of $4.77\times 10^{-2}$ at equal bare frequencies and $3.31\times 10^{-3}$ at compensation.

\begin{figure}[t]
\centering\includegraphics[scale=1.00594]{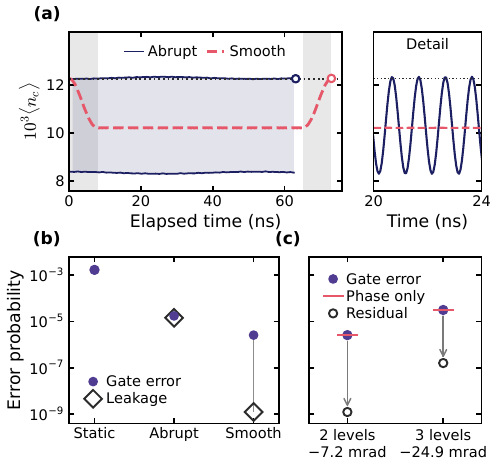}
\caption{Logical return and lossless gate error at compensation. The smooth pulse has 7.96~ns ramps. (a) Mean photon number for \(\ket{11_L}\) in the two-level model. The indigo band spans the sampled extrema for abrupt switching. The detail resolves both trajectories from 20 to 24~ns. The dotted line marks the idle value, gray strips the smooth ramps, and circles the readout times. (b) Two-level gate error (filled circles) and mean leakage from the dressed logical space for the two pulses (open diamonds). The static gate starts in the cavity vacuum and traces out the final field. Both pulses use the dressed idle states and population-calibrated durations. (c) For the smooth pulse, short lines give the phase-only prediction [Eq.~\eqref{eq:phaseonly}]. Arrows connect the full error to the residual after numerical phase removal (open circles). Labels give \(\phi_{ZZ}\).}
\label{fig:preturn}
\end{figure}

With abrupt switching, the photon occupation for $|11_{L}\rangle$ oscillates during the hold [Fig.~\ref{fig:preturn}(a)].
Smooth ramping suppresses these oscillations, and the final mean photon number is 0.01227, close to its idle value of 0.01226.
This finite occupation is expected for a dressed state.
We test return to the idle logical subspace by projecting onto its four logical states.

Figure~\ref{fig:preturn}(b) compares the lossless two-level gates at the same compensated frequency.
The static protocol gives a gate error of $1.67\times 10^{-3}$.
With each pulse timed separately from populations in the same dressed idle basis, smoothing the switch reduces the mean leakage from $1.43\times 10^{-5}$ to $1.24\times 10^{-9}$, a factor of about $1.15\times 10^{4}$.
The gate error falls only by a factor of 6.7, from $1.72\times 10^{-5}$ to $2.57\times 10^{-6}$.
This disparity after smooth switching motivates a check of the relative phases within the logical subspace.

\subsection{Multilevel enhancement of the conditional phase}
\label{sec:multilevel}

The population calibration probes only the one-excitation sector.
Excitation conservation keeps the third level inaccessible there, and the same calibration therefore applies in the three-level model.
The single-excitation populations leave the conditional phase undetermined.
To see how the third level affects this phase, consider the input $|11_{L}\rangle$.
It can visit the bare configurations $|20,0_{c}\rangle$ and $|02,0_{c}\rangle$ by cavity-mediated exchange.
Their virtual occupation shifts the energy of the doubly excited state and changes its accumulated phase, a source of residual $ZZ$ interaction in weakly anharmonic circuits~\cite{Solgun2022}.
To retain this effect, we model each transmon as a weakly anharmonic oscillator~\cite{Koch2007}, with lowering operator $b_{i}$, occupation $n_{i}=b_{i}^{\dagger}b_{i}$, and anharmonicity $\alpha_{i}$ from Table~\ref{tab:device},
\begin{align}
H_3(t)={}&\sum_i\left[\delta_i(t)n_i+\frac{\alpha_i}{2}n_i(n_i-1)\right]\nonumber\\
&+\sum_i g_i(a^\dagger b_i+ab_i^\dagger).
\label{eq:transmon}
\end{align}

For readout we track the four idle states in this enlarged space.
To include loss, we replace $\sigma_{i}^{-}$ with $b_{i}$ in Eq.~\eqref{eq:master} and take $n_{i}=b_{i}^{\dagger}b_{i}$.
At equal bare frequencies and at compensation, the lossless errors are $4.52\times 10^{-2}$ and $3.11\times 10^{-5}$, respectively.
With the reference loss rates and the lossless calibrations, the three-level average logical gate fidelity rises from 0.9523 at equal bare frequencies to 0.9967 at compensation.

A residual conditional phase dominates the lossless three-level gate error at both compensated ramp durations studied here.
For the 7.96~ns ramps, the mean leakage is only $1.61\times 10^{-7}$.
Let $k_{00}$ and $k_{11}$ denote the zero- and two-excitation diagonal entries of $K_{L}$, and $K_{L,1}$ its single-excitation block.
The accumulated $ZZ$-type phase $\phi_{ZZ}=\arg(k_{00}k_{11}/\det K_{L,1})$ is invariant under local $Z$ rotations.
In superconducting exchange gates it can be measured separately by Ramsey interferometry~\cite{Foxen2020}.
For this pulse it is $-0.0072$~rad for two levels and $-0.0249$~rad for three.
For an otherwise ideal exchange with only this extra phase, local and global phase corrections leave the error unitary $U_{\mathrm{err}}=\exp(i\phi_{ZZ}\sigma_{z,1}\sigma_{z,2}/4)$.
Its trace is $4\cos(\phi_{ZZ}/4)$.
Substitution in Eq.~\eqref{eq:pulsed-fidelity} gives
\begin{equation}
1-F_{\mathrm{phase}}=\frac{4}{5}\sin^{2}\!\left(\frac{\phi_{ZZ}}{4}\right)\simeq\frac{\phi_{ZZ}^{2}}{20}.
\label{eq:phaseonly}
\end{equation}
For two and three levels, Eq.~\eqref{eq:phaseonly} predicts errors of $2.566\times 10^{-6}$ and $3.098\times 10^{-5}$, respectively, close to the full lossless errors of $2.567\times 10^{-6}$ and $3.114\times 10^{-5}$ [Fig.~\ref{fig:preturn}(c)].
To isolate the effect of this phase, we multiply $k_{11}$ by $e^{-i\phi_{ZZ}}$ and refit the local $Z$ rotations.
The residual errors, $1.24\times 10^{-9}$ and $1.61\times 10^{-7}$, agree with the respective mean leakages to the precision shown.
Thus the third level enhances a conditional phase already present in the two-level gate.
This phase removal serves only as a diagnostic, whereas all reported gate fidelities allow local $Z$ rotations alone.
For shorter 3.18~ns ramps the same test reduces the three-level error from $2.54\times 10^{-5}$ to $1.14\times 10^{-7}$ at the calibrated duration of 66.57~ns.

For the anharmonicities in Table~\ref{tab:device}, the pulse stays at least 240~MHz from the bare $|11,0_{c}\rangle-|02,0_{c}\rangle$ resonance at $\Delta_{q}=\alpha_{2}$.
With $(\alpha_{1},\alpha_{2})/(2\pi)=(-250,-270)$~MHz, the same pulse with 7.96~ns ramps comes within 70~MHz of this resonance at idle, and the mean leakage rises to $8.40\times 10^{-5}$, comparable to the phase-only error of $7.16\times 10^{-5}$.

The three-level scan in Fig.~\ref{fig:scheme}(d) gives a best plateau of $-8.65$~MHz, about 0.01~MHz from the two-level fit.
Refining the plateau reduces the three-level lossless error by only $3.7\times 10^{-7}$ relative to analytic compensation.
At the refined plateau the pulse has a slightly smaller conditional phase even though its final leakage increases.
Appendix~\ref{app:controls} compares additional ramp shapes and mean detunings.
For eighteen static three-level settings, it also compares gates calibrated by matching the single-qubit dressed frequencies with gates refined numerically.

\section{Conclusion}
For fixed, unequal couplings, adjusting the bare frequency difference cancels the differential dispersive shift and restores complete exchange in the effective model.
Bell preparation also succeeds across a surrounding frequency interval, because equal sharing requires only half transfer.
In the dispersive regime, the exchange rate sets both the width of this window and the speed of the transfer.
Reducing the weaker coupling therefore narrows the frequency tolerance while lengthening the preparation time.

In the effective model, each frequency in this window yields the same four-state half-exchange gate when the stopping time and local $Z$ phases are chosen for that frequency.
The full cavity dynamics reveal two distinct failure mechanisms: incomplete return to the cavity vacuum and amplitude-and-phase mismatch within the vacuum branch.
At equal bare frequencies, the cavity can return nearly to vacuum while mismatch dominates the error.
Detuning compensation suppresses this mismatch, leaving incomplete vacuum return as the primary lossless error.
Waiting longer near a window edge can improve the cavity return, yet the extra exposure to decoherence can outweigh that gain.

In the simulated transmon circuit, the analytic offset directly supplies the pulse plateau, and single-excitation exchange sets the pulse duration.
Smooth ramping suppresses cavity oscillations and returns the system closely to its dressed logical subspace, leaving leakage negligible.
Because the third transmon level is inaccessible to a single excitation, it leaves the timing calibration unchanged while enhancing the residual conditional phase already present in the two-level gate.
This phase accounts for nearly all of the remaining lossless error on the compensated plateau.
Even when fabrication fixes the couplings at unequal values, frequency tuning and population measurements can calibrate the exchange.
A separate phase check tests the gate on superpositions involving the doubly excited state.

\begin{acknowledgments}
This work is supported by the National Natural Science Foundation of China (Grant No.~12205383) and the Hunan Provincial Natural Science Foundation (Grant No.~2024JJ6483).
\end{acknowledgments}

\appendix
\section{Second-order elimination of the cavity}
\label{app:dispersive}
In the cavity rotating frame let \(X_i=a\sigma_i^+\) denote absorption by qubit \(i\), and \(X_i^\dagger\) emission. Then \(H_{\rm rot}=H_0+V\), with \(H_0=\sum_i\delta_i n_i\) and \(V=\sum_i g_i(X_i+X_i^\dagger)\).
The Schrieffer--Wolff transformation~\cite{Bravyi2011} has the expansion
\begin{align}
 e^S H_{\rm rot}e^{-S}
 &= H_{\rm rot}+[S,H_{\rm rot}]\nonumber\\
 &\quad+\frac{1}{2}[S,[S,H_{\rm rot}]]+\cdots .
 \label{eq:sw-expansion}
\end{align}
With \(S\) of first order in the couplings, the linear term is \(V+[S,H_0]\).
To cancel it, choose the anti-Hermitian generator \(S=\sum_i s_i(X_i-X_i^\dagger)\) with real \(s_i\). Absorption changes the energy under \(H_0\) by \(\delta_i\), hence \([H_0,X_i]=\delta_i X_i\) and \([H_0,X_i^\dagger]=-\delta_i X_i^\dagger\). It follows that
\begin{equation}
 V+[S,H_0]=\sum_i(g_i-s_i\delta_i)(X_i+X_i^\dagger).
 \label{eq:sw-generator}
\end{equation}
Choosing \(s_i=g_i/\delta_i\) gives \([S,H_0]=-V\). The second-order correction in Eq.~\eqref{eq:sw-expansion} then reduces to
\begin{equation}
 [S,V]+\frac{1}{2}[S,[S,H_0]]
 =[S,V]-\frac{1}{2}[S,V]=\frac{1}{2}[S,V].
 \label{eq:sw-second}
\end{equation}

We can now take the cavity vacuum matrix element, denoted by \(\langle O\rangle_0={}_c\langle0|O|0\rangle_c\), which leaves an operator on the qubits.
Of the products in \(SV\) and \(VS\), only \(X_i X_j^\dagger\) survives. Qubit \(j\) emits a photon before qubit \(i\) absorbs it, giving \(\langle X_i X_j^\dagger\rangle_0=\sigma_i^+\sigma_j^-\).
The two terms in the commutator are therefore
\begin{gather}
 \langle SV\rangle_0 = \sum_{i,j}\frac{g_i g_j}{\delta_i}\,
                         \sigma_i^+\sigma_j^-, \nonumber\\
 \langle VS\rangle_0 = -\sum_{i,j}\frac{g_i g_j}{\delta_j}\,
                         \sigma_i^+\sigma_j^- .
 \label{eq:sw-products}
\end{gather}
In the first line \(S\) acts at absorption and supplies the inverse detuning of qubit \(i\). In the second it acts at emission and supplies that of qubit \(j\).
Taking half the difference gives Eq.~\eqref{eq:vac-comm}. For \(i=j\) it gives the qubit frequency shift. For \(i\ne j\) the exchange matrix element contains the mean of the two inverse detunings.

\section{From equal sharing to a half-exchange gate}
\label{app:half}
In a frame rotating both qubits at \(\bar h=(h_1+h_2)/2\), the vacuum Hamiltonian in Eq.~\eqref{eq:four-state-vac} becomes \(H_{\rm vac}^{(2)}-\bar h(n_1+n_2)\). It leaves \(\ket{00}\) and \(\ket{11}\) stationary. In the one-excitation block, \(h=J\tau_x+\widetilde\Delta\tau_z/2\) satisfies \(h^2=\Omega^2 I\). Its propagator is therefore
\begin{equation}
 U_1(t)=\cos(\Omega t)I-i\frac{\sin(\Omega t)}{\Omega}\,h .
 \label{eq:effective-propagator}
\end{equation}
At the first equal-sharing time in Eq.~\eqref{eq:first-sharing}, the transfer probability is one half. For the positive \(J\) used here, both off-diagonal elements of Eq.~\eqref{eq:effective-propagator} are then \(-i/\sqrt{2}\). The diagonal elements are \(e^{i\phi}/\sqrt{2}\) and \(e^{-i\phi}/\sqrt{2}\), as in Eq.~\eqref{eq:balanced-block}.
With \(\sigma_z=\ket{0}\bra{0}-\ket{1}\bra{1}\) and the computational order of Eq.~\eqref{eq:exchange}, the opposite local rotations \(Z_1(\theta)Z_2(-\theta)\) have diagonal entries \((1,e^{i\theta},e^{-i\theta},1)\). Apply this pair with \(\theta=-\phi/2\) both before and after the evolution. The phases on the diagonal of Eq.~\eqref{eq:balanced-block} cancel, its off-diagonal entries retain their values, and both even-excitation states remain unchanged. The resulting four-state operation is \(U_{\rm tar}\). Returning to the original frame adds the product of the two local rotations \(e^{-i\bar h n_1 t_*}\) and \(e^{-i\bar h n_2 t_*}\).

\section{Gate fidelity and return to the vacuum}
\label{app:fidelity}
For one initial excitation, write the qubit vector accompanying the cavity vacuum as \(\ket v=c_1\ket{10}+c_2\ket{01}\). The zero- and one-photon states are orthogonal, hence tracing out the cavity gives
\begin{equation}
 \rho_q=\ket v\bra v+P_c\ket{00}\bra{00}.
 \label{eq:one-excitation-state}
\end{equation}
Choosing the Bell phase to align the two amplitudes gives \(F_B=(|c_1|+|c_2|)^2/2\). For the concurrence~\cite{Wootters1998}, the spin flip conjugates the amplitudes, interchanges \(\ket{10}\) and \(\ket{01}\), and takes \(\ket{00}\) to \(-\ket{11}\). Only the single-excitation block contributes to the product of \(\rho_q\) and its spin flip. The only possible nonzero eigenvalue of that product is \(4|c_1c_2|^2\). Thus \(C=2|c_1c_2|\), and \(\langle v|v\rangle=1-P_c\) gives Eq.~\eqref{eq:bell}.

For a gate, the input \(\ket{\psi}\) is arbitrary and the local rotations are held fixed across inputs. The fidelity with its ideal output is \(\sum_\nu|\bra\psi M_\nu\ket\psi|^2\), with \(M_\nu=U_{\rm tar}^\dagger K'_\nu\) and \(\nu\) labeling the Kraus operators. The Haar average of two copies of the input density matrix is \((I+\mathsf{S})/[d(d+1)]\), where \(\mathsf{S}\) swaps the copies. Taking its trace against \(M_\nu\otimes M_\nu^\dagger\) gives
\begin{equation}
 \int d\psi\,|\bra\psi M_\nu\ket\psi|^2
 =\frac{|\Tr M_\nu|^2+\Tr(M_\nu^\dagger M_\nu)}{d(d+1)}.
 \label{eq:haar-moment}
\end{equation}
Summing over \(\nu\) and setting \(d=4\) gives Eq.~\eqref{eq:fidelity}. The same average applies when the output is projected onto a logical subspace, as for the pulsed gates in Sec.~\ref{sec:experiment} and the static three-level gates in Appendix~\ref{app:controls}. For the unnormalized output, \(\sum_\nu\Tr(K_\nu^\dagger K_\nu)/4\) is the mean probability of remaining in that subspace.

In the closed two-level model with initial cavity vacuum, the Kraus index is the final photon number \(n\). Excitation conservation implies that \(K_n\) lowers the qubit excitation by \(n\), whereas the target and the local phase rotations preserve it. Thus \(\Tr M_n=0\) for \(n>0\). Trace preservation fixes \(\sum_n\Tr(K_n^\dagger K_n)=4\), leaving \(F_{\rm avg}=(4+16|A|^2)/20\), with \(A=\Tr(U_{\rm tar}^\dagger K'_0)/4\).

In the vacuum branch, write \(K'_0=A U_{\rm tar}+R\). By construction \(\Tr(U_{\rm tar}^\dagger R)=0\), hence
\begin{equation}
 4\overline P_0=\Tr({K'_0}^\dagger K'_0)=4|A|^2+\|R\|^2 .
 \label{eq:vac-orthogonal}
\end{equation}
Eliminating \(|A|^2\) gives Eqs.~\eqref{eq:ledger} and~\eqref{eq:mismatch}. At a given vacuum return probability \(\overline P_0\), the gate reaches its fidelity ceiling \((1+4\overline P_0)/5\) when \(K'_0=A U_{\rm tar}\). Any mismatch \(R\) in the vacuum branch lowers the fidelity by \(\|R\|^2/5\).

\section{Physical controls and numerical comparisons}
\label{app:controls}
For Fig.~\ref{fig:reach}(b), we use 151 coupling ratios in \([0.05,1]\) at \(\bar\delta=20g_1\). At each ratio we solve Eq.~\eqref{eq:comp} for the compensation frequency and evaluate the exchange \(J_{\rm comp}\) there. We maximize the full-model concurrence separately for equal bare frequencies and compensation over the same interval \([0,4\pi/|J_{\rm comp}|]\). This covers four effective population cycles at compensation, including the slow exchange at \(r=0.05\), where the upper limit is \(g_1t=5026.54\). We sample at least 32 intervals per fastest beat period and refine the candidate peaks. A separate interpolation bound on \(C^2=4P_1P_2\) checks both maxima to absolute tolerance \(2\times10^{-10}\) in concurrence.

For Figs.~\ref{fig:reach}(c) and \ref{fig:reach}(d), each mean detuning uses 197 coupling ratios in \([0.1,1]\) and 6369 bare frequency differences in \([-2g_1,2g_1]\), uniformly spaced. We retain \(|\chi|\le10\) and \(\min_i|\delta_i|\ge0.5g_1\). At each setting we maximize concurrence over \([0,4\pi/\Omega]\), refining time intervals that can still contain the maximum using a bound on the second time derivative of \(C^2\). The absolute tolerance in concurrence is \(2\times10^{-9}\). We bin the peak concurrences in \(\chi\) with width 0.025 for both panels. At each of the 15 mean detunings in (d), we subtract Eq.~\eqref{eq:Cmax} at the center of each occupied bin from the median in that bin. We average the squared deviations with equal bin weights over the indicated range of \(\chi\) and take the square root.

The initial state for Figs.~\ref{fig:reach}--\ref{fig:map} is \(\ket{01,0_c}\). Figure~\ref{fig:map}(a) samples 65 coupling ratios from 0.1 to 1 and 201 offsets \(\Delta_q/g_1\) from \(-1\) to 1. We bracket peaks at \(g_1\Delta t\le0.045\), refine each bracket, and test both endpoints. At 18 test points, a step of 0.018 changes peak fidelities by less than \(10^{-9}\). For panels (b,c) we maximize \(F_B\) over \([0.5,2.5]t_B\) at 4439 frequencies per cut and at the compensation root. Within (c) the spacing is at most \(10^{-4}g_1\). Figure~\ref{fig:gate} uses the stronger qubit for its Bell diagnostic. At every frequency we locate the peaks in Bell fidelity and average gate fidelity separately in \([0.5,1.5]t_B\), comparing all candidate local maxima and the endpoints. Increasing the initial sampling from 1500 to 6001 time points changes the peak heights by less than \(10^{-12}\). A separate 32-start optimization of the local phases at the selected gate times agrees to this precision. At \(\bar\delta=20g_1\), the sampled Bell and gate optima occur at slightly different frequencies. The lowest sampled Bell error occurs at the \(\chi=+1\) boundary, \(\Delta_q/g_1=-0.02804\), while the gate reaches \(F_{\rm avg}=0.999788\) at \(-0.02818\) and \(g_1t=103.53\).

Figure~\ref{fig:loss}(b) uses a \(21\times21\) grid of normalized rates from 0 to 2 at fixed \(\gamma_{\phi,0}\). For the dashed line we solve \(\Delta F=0\) at 41 equally spaced cavity loss rates with \(\gamma_\phi=0\). To check the numerical propagation, we repeat the calculation at the grid corners and center using two half steps with the same Liouvillian. The resulting fidelity gains agree with the single-step values to within \(10^{-12}\).

We also compare the refined and compensated gates along two other cuts through the loss rates. At fixed \(\kappa=\kappa_0\) and \(\gamma_1=\gamma_{1,0}\), the fidelities cross at \(\gamma_\phi=0.598\,\gamma_{\phi,0}\). When all three rates scale together, the crossing occurs at 0.841 times their respective reference values.

The three static settings used in Sec.~\ref{sec:loss}, in the order equal bare frequencies, compensation and refinement, have \(\Delta_q/g_1=(0,-0.096504,-0.056255)\) and \(g_1T=(30.184,39.601,51.868)\). Their mean vacuum returns are \((0.999234,0.997941,0.998980)\) and their lossless average gate fidelities are \((0.940268,0.998334,0.999169)\).

\begin{figure}[tb]
\centering\includegraphics[scale=1.00594]{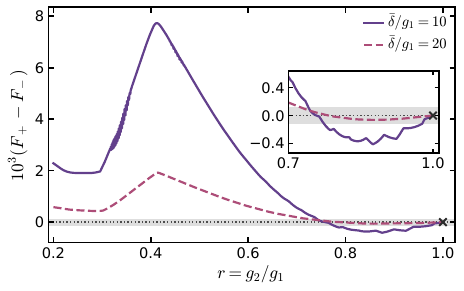}
\caption{Difference \(10^3(F_+-F_-)\) between the average gate fidelities at the \(\chi=+1\) and \(\chi=-1\) boundaries. At each boundary we select the time of highest fidelity within its own search interval. Each curve uses 3581 coupling ratios. The inset enlarges the approach to equal coupling. The gray band marks the comparison threshold. For \(|F_+-F_-|\le10^{-4}\), we assign no preference to either boundary. The cross marks exact equality by exchange symmetry.}
\label{fig:edges}
\end{figure}

For Fig.~\ref{fig:edges}, we sample \(0.2\le r\le1\) at intervals of 0.0005, refined to 0.00005 on \([0.31,0.37]\) and \([0.43,0.48]\). At each boundary we compare the gate fidelity at both ends of \([0.5,2.8]t_*\) and at its time peaks. Near \(r=0.34\) at \(\bar\delta=10g_1\), successive peaks pass through the upper time limit as \(r\) varies, producing the ripples on the rising flank. We double the time sampling from 20 to 40 intervals per nominal cavity period \(2\pi/\bar\delta\) and the phase grid from 32 to 64 directions, with a further doubling at selected ratios. An independent 32-start phase fit checks each selected gate. These convergence checks agree within \(10^{-12}\) in fidelity. The reporting threshold of \(5\times10^{-5}\) per boundary gives a band of \(\pm10^{-4}\) for the fidelity difference.

The \(\chi=+1\) boundary has its largest sampled advantage near \(r=0.41\) for both mean detunings. At \(\bar\delta=10g_1\), the \(\chi=-1\) boundary leads by more than \(10^{-4}\) over the sampled range \(0.7720\le r\le0.9785\). The small cusp near \(r=0.875\) occurs when two peaks of the gate fidelity at \(\chi=+1\) exchange order and the best gate time switches from \(g_1T\simeq14.53\) to \(13.91\). At \(20g_1\) the difference stays within \(10^{-4}\) for \(r\ge0.731\). At \(r=1\) and equal bare frequencies the Hamiltonian has the permutation symmetry of identical qubits coupled to a common mode~\cite{Lu2021Dicke}. At finite offset, interchanging the qubits reverses \(\Delta_q\) and maps one boundary onto the other, giving equal gate fidelities. 

Subtracting Eq.~\eqref{eq:ledger} between the boundaries gives \(F_+-F_-=(4/5)\Delta\overline P_0-\Delta\varepsilon_{\rm match}\), with each difference evaluated as the value at \(\chi=+1\) minus that at \(\chi=-1\). At \(r=0.85,\ \bar\delta=10g_1\) the two terms are \(-6.45\times10^{-4}\) and \(+2.83\times10^{-4}\), respectively. Their sum favors the \(\chi=-1\) boundary. At \(r=0.20\) the \(\chi=+1\) boundary improves return for all three excited inputs at both mean detunings, most strongly for \(\ket{01}\), with the excitation on the weaker qubit. At \(r=0.70,\ \bar\delta=10g_1\), moving from \(\chi=-1\) to \(\chi=+1\) raises the return probabilities for \(\ket{10}\) and \(\ket{01}\) by 0.00954 and 0.00223, respectively, and lowers that for \(\ket{11}\) by 0.01061. For equal couplings the single-excitation returns exchange under qubit relabeling.

The pulse starts at \(\Delta_q^{\rm idle}\) and reaches \(\Delta_q^{\rm pl}\) in time \(t_r\) at fixed mean detuning. During the first ramp,
\(\Delta_q(t)=\Delta_q^{\rm idle}+(\Delta_q^{\rm pl}-\Delta_q^{\rm idle})s(t)\).
For a half-cosine ramp the interpolation function is
\begin{equation*}
s(t)=\frac{1}{2}\left[1-\cos\!\left(\frac{\pi t}{t_r}\right)\right],\qquad 0\le t\le t_r .
\end{equation*}
The plateau lasts from \(t_r\) to \(T-t_r\). The return ramp uses \(s(T-t)\). For abrupt switching the ramp duration is zero. We select the duration of each pulse separately using the same single-excitation population score.

We scan \(-0.18\le\Delta_q/g_1\le0.02\) with spacings 0.001 and 0.0005. At each frequency we maximize \(S(T)\) over all resolved peaks and both endpoints of \([T_0/2,3T_0/2]\), using \(T_0\) at compensation. Among scores within \(10^{-12}\) of the maximum, we choose the time closest to \(T_0\). We then fit the local phases using all four inputs and refine up to the ten highest frequency peaks in the lossless logical fidelity on each grid. The gray band in Fig.~\ref{fig:scheme}(d) spans 159 consecutive sampled frequencies, from \(-13.05\) to \(-5.15~\mathrm{MHz}\), where each model stays within twice its lossless error at compensation. The fitted plateaus differ by about 0.01~MHz. Using either changes each model's fidelity by less than \(10^{-10}\).

Increasing the sampling from 64 to 256 intervals per cavity period and tightening the propagation tolerances change the lossless fidelities by less than \(10^{-10}\) at all three plateaus in both models. For the smooth compensated pulse, increasing the sampling from 256 to 1024 and tightening the relative tolerance from \(2\times10^{-13}\) to \(2.3\times10^{-14}\) change the phase-removed errors in Fig.~\ref{fig:preturn}(c) by less than \(5\times10^{-13}\) in both models. An independent 32-start phase fit agrees within \(10^{-10}\). Doubling the fourth-order steps per ramp changes the lossy fidelity and mean leakage by less than \(2\times10^{-10}\).

For the waveform comparison, the linear and quintic incoming ramps use \(s=u\) and \(s=10u^3-15u^4+6u^5\), respectively, with \(u=t/t_r\). Each shape is calibrated separately. At compensation the three-level gate errors with reference loss range from 0.00304 to 0.00305 for 3.18~ns edges and from 0.00332 to 0.00342 for 7.96~ns edges. In this comparison the duration of the ramps matters more than their shape at fixed duration. At the other mean detunings in Table~\ref{tab:device}, we retain the idle difference and 7.96~ns cosine ramps, update the compensation frequency and \(T_0\), and select the duration from the simulated populations. At 0.90~GHz the three-level errors with loss are 0.04611 at equal bare frequencies and 0.00315 at compensation. At 1.10~GHz they are 0.04908 and 0.00354.

For the static three-level comparison, Eq.~\eqref{eq:transmon} is evaluated at constant bias with the cavity initially in vacuum.
The eighteen settings combine \(r=0.2,0.4,0.7\), \(\bar\delta/g_1=10,20\), and \((\alpha_1,\alpha_2)/g_1=(-3,-3.3),(-4,-4.4),(-5,-3.6)\).
For the baseline gate, we fix the bare frequency difference by matching the qubit-like dressed frequencies obtained with each qubit coupled separately to the cavity.
For the refined gate, we scan up to \(3|J|\) on either side, using \(J\) at the matched frequency difference.
At each frequency in either calculation, we maximize the lossless gate fidelity over the four local \(Z\) angles and the duration in \([0.5,1.5]t_B\), using \(t_B=\pi/(4|J|)\) at that frequency.

With loss, each gate retains its calibrated frequency, duration, and phases. In Eq.~\eqref{eq:master} we use \(H_3\), replace \(\sigma_i^-\) by \(b_i\), and take \(n_i=b_i^\dagger b_i\), at the combined reference rates of Fig.~\ref{fig:loss}.
We propagate all sixteen computational density-matrix units, trace out the cavity, and retain the unnormalized computational output block.
The Hamiltonian conserves excitation number, and the zero-temperature bath adds none. Computational inputs can therefore populate at most two cavity photons. Allowing a third cavity photon changes the lossless gate fidelities by at most \(3.6\times10^{-15}\). Counterrotating terms, if retained, would couple sectors differing by two excitations~\cite{Li2024ARM}.

Across the eighteen refined gates the lossless fidelities range from 0.997305 to 0.999704 and the open-system fidelities from 0.994182 to 0.997947.
For the refined gates without loss, the mean population outside the computational qubit levels at readout is at most \(8.263\times10^{-4}\).
Refining the frequency improves the fidelity at all eighteen settings without loss and at twelve with loss.

\section{Closed form for the compensation frequency}
\label{app:frequency}
The compensation root approaches zero continuously as the couplings become equal. At fixed mean detuning, the slope of the residual mismatch is
\begin{equation*}
 \frac{\mathrm{d}\widetilde\Delta}{\mathrm{d}\Delta_q}
 =1-\frac{1}{2}\left[\left(\frac{g_1}{\delta_1}\right)^2+\left(\frac{g_2}{\delta_2}\right)^2\right].
\end{equation*}
The positive slope makes the mismatch strictly increasing throughout the dispersive interval around equal bare frequencies. Its zero on this branch is therefore unique.

Let \(x=\Delta_q\), \(b=\bar\delta\), \(p=4b^2-2(g_1^2+g_2^2)\), and \(q=4b(g_1^2-g_2^2)\). Multiplying Eq.~\eqref{eq:comp} by \(b^2-x^2/4\) gives \(x^3-px-q=0\). In the same-side dispersive regime used here, \(p>0\) and \(|q|<2(p/3)^{3/2}\). Substituting \(x=-2\sqrt{p/3}\sin\theta\) and taking the branch continuous from zero at vanishing coupling gives
\begin{equation}
 x_{\rm comp}=-2\sqrt{\frac{p}{3}}\,
 \sin\!\left[\frac{1}{3}\arcsin\!\frac{q}{2\left(\frac{p}{3}\right)^{3/2}}\right].
 \label{eq:comp-closed}
\end{equation}
This solves the second-order matching condition without expanding in \(x/b\). Equal couplings give zero offset, and interchanging the couplings reverses its sign.

\end{document}